\pdfoutput=1
\documentclass[conference]{IEEEtran}
\IEEEoverridecommandlockouts

\usepackage{cite}
\usepackage{amsmath,amssymb,amsfonts}
\usepackage{graphicx}
\usepackage{textcomp}
\usepackage{xcolor}
\usepackage{array}
\usepackage{eso-pic}

\begin{document}

\AddToShipoutPictureFG*{%
  \AtPageLowerLeft{%
    \put(\LenToUnit{49bp},\LenToUnit{61.825bp}){%
      {\color[gray]{0.75}\rule{514bp}{0.35bp}}}%
    \put(\LenToUnit{49bp},\LenToUnit{27.4757bp}){%
      \parbox[b]{514bp}{%
        \color[gray]{0.22}%
        \fontfamily{phv}\fontsize{7.4bp}{9.78465bp}\selectfont\raggedright
        \textcopyright{} 2026 IEEE. Personal use of this material is permitted.
        Permission from IEEE must be obtained for all other uses, in any current
        or future media, including reprinting/republishing this material for
        advertising or promotional purposes, creating new collective works, for
        resale or redistribution to servers or lists, or reuse of any copyrighted
        component of this work in other works.}}%
  }%
}

\title{Breaking the Tie: Personalized Reranking for\\
Relevance-Saturated Educational User-Generated\\
Content Search}

\author{\IEEEauthorblockN{Anbang Wu\thanks{The author was with Quizlet, Inc. when this work was performed.}}
\IEEEauthorblockA{\textit{Quizlet}\\
New York, NY, USA\\
anbangwu@g.ucla.edu}}

\maketitle

\begin{abstract}
In large-scale educational user-generated content search, strong semantic
retrieval leaves a persistent gap: head queries yield relevance-saturated
candidate pools where scores cluster tightly and ranking shifts from topical
matching to fine-grained differentiation among near-tied candidates. We present
a production case study from Quizlet, a leading educational technology platform,
deploying a personalized LambdaMART reranker atop semantic retrieval. In a
large-scale randomized online experiment (approximately 5.8 million sessions),
retrieving and reranking a candidate pool twice the size of the displayed result
set yields a statistically significant 2.70 percent lift in Search-to-Study, with
the downstream engagement lift sustained across the seven-day measurement window
(study time 0.91
percent, engaged learner rate 0.56 percent). An offline ablation shows that user
features are load-bearing, while feature importance shows that user
subject-affinity signals dominate and the semantic score ranks 32nd; together,
these results indicate that the reranker learns complementary signal beyond what
retrieval already captures.
\end{abstract}


\section{Introduction}
Search over user-generated educational content becomes qualitatively different
when the corpus contains large volumes of highly homogeneous content. On Quizlet,
an educational technology platform serving tens of millions of learners across
hundreds of millions of study sets, head queries such as \emph{mitosis} (86,302
exact-title matches) and \emph{photosynthesis} (142,837) present retrieval with
hundreds of thousands of candidates with effectively identical titles. In this
regime, ranking is less about finding a relevant result---almost all candidates
are topically relevant---and more about reliably selecting the single best match
for this learner right now.

Strong semantic retrieval does not resolve this: retrieved candidates remain
near-tied on relevance score, and small score differences no longer proxy utility
reliably. Global heuristic boosts (popularity, recency) are similarly ineffective
under saturation---they shift scores without breaking near-ties in large,
homogeneous pools. The remaining differentiator is user relevance: personalized
signals encoding behavioral history, subject affinity, and learning context.

We deploy a two-stage architecture---semantic retrieval for topical recall
followed by a personalized learning-to-rank (LTR) reranker for top-$K$
selection---and validate it via large-scale randomized online experimentation
with study-based supervision. Our contributions are:
\begin{enumerate}
\item We characterize relevance saturation in production user-generated content
search (Sec.~II): 86.6\% of head queries have semantic top-6 score spread
$\le 0.10$; BM25 median spread is 0.000.
\item We present a production LTR system (Sec.~III) with Kubernetes autoscaling,
graceful fallback, and sub-350 ms p99 latency at 5.8M-session scale.
\item We show user behavioral signals are load-bearing: LTR without user features
underperforms the retrieval baseline by 22.6\% offline; adding them yields
+4.9\% (Sec.~V).
\item We surface reranking depth as an underexploited deployment lever and report
significant downstream engagement metrics sustained across the seven-day
measurement window, not transient novelty (Sec.~VI).
\end{enumerate}

\noindent\textbf{Related Work.} LTR \cite{liu2009} and LambdaMART \cite{wu2010}
are standard approaches to supervised ranking. Neural retrieval \cite{xiong2021},
\cite{khattab2020} has improved query-content matching but does not resolve
differentiation under saturation. Personalization has long leveraged behavioral
history \cite{teevan2005}; personalized dense retrieval \cite{zeng2023} and
personalized LTR \cite{yu2021} are recent extensions. We treat semantic retrieval
as a strong topical prior and focus the reranker on user-conditioned
differentiation, validated via randomized online experimentation
\cite{kohavi2009} rather than click-based proxies \cite{joachims2017}.

\section{Relevance Saturation in User-Generated Content Search}
\begin{figure*}[t]
\centering
\includegraphics[width=0.71\textwidth]{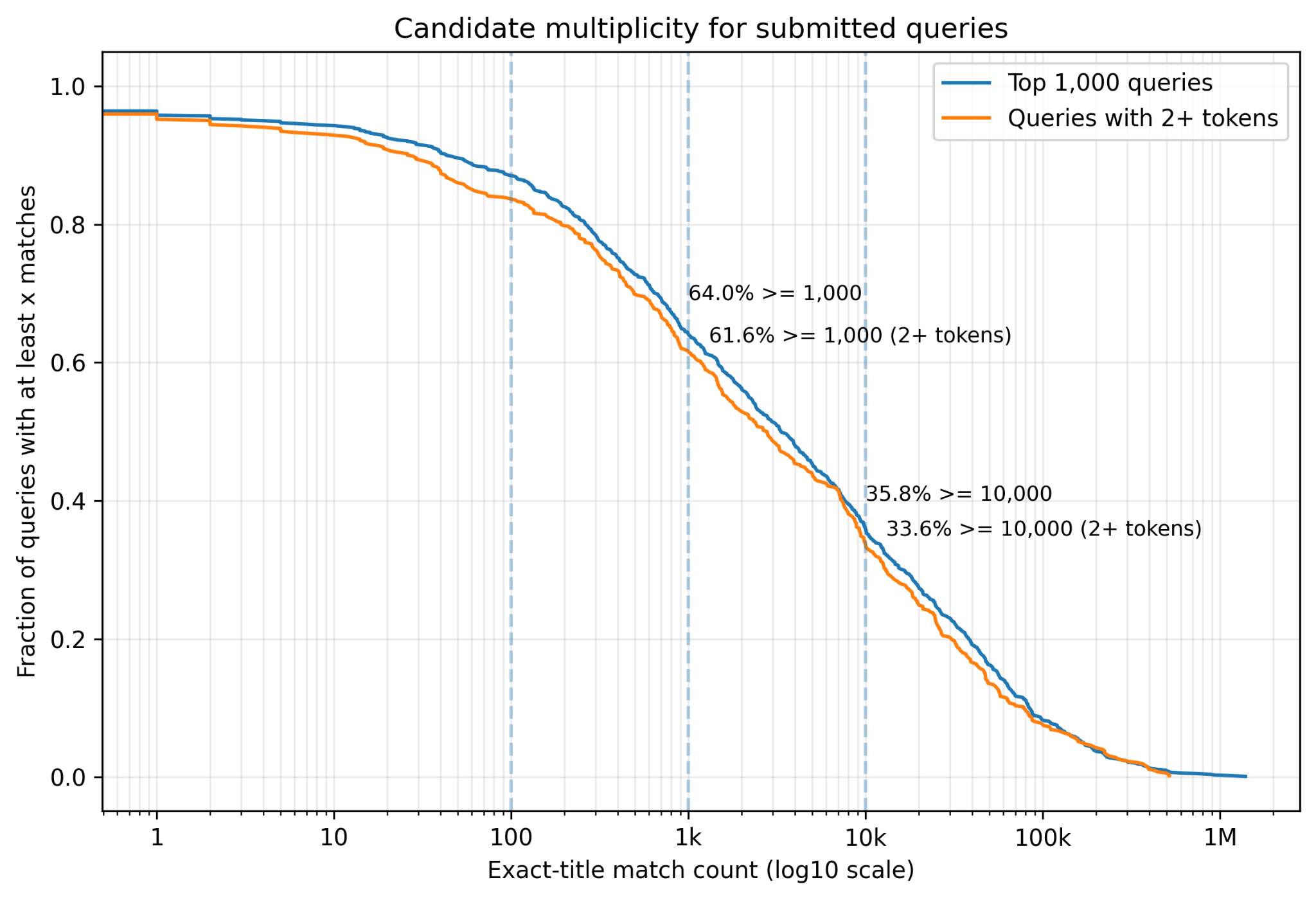}
\caption{Candidate multiplicity for submitted queries (log-scale x-axis). 64.0\%
of head queries have $\ge 1{,}000$ exact-title matches.}
\label{fig:mult}
\end{figure*}

\noindent\textbf{Candidate Multiplicity.} To quantify the differentiation
challenge, we analyzed the top 1,000 submitted queries (January 2026), counting
public sets with exact normalized-title matches. Results (Fig.~\ref{fig:mult})
are striking: the median query has 3,308 exact-title matches; 64.0\% of head
queries have $\ge 1{,}000$ and 35.8\% have $\ge 10{,}000$. Multi-token queries
show similar patterns (median 2,781; 61.6\% $\ge 1{,}000$).

\noindent\textbf{Score Clustering.} Beyond volume, retrieval scores are tightly
clustered. We define the top-6 score spread as the range among displayed set
scores. Across the top 1,000 queries, the median semantic (cosine) spread is
0.053 and 86.6\% of queries have spread $\le 0.10$. BM25 scores are even weaker:
median spread 0.000, with 51.6\% showing exact zero spread across the top-6
display shelf. Retrieval scores alone provide limited differentiation signal for
the most common queries, motivating a dedicated reranking layer.

\section{Production System}
\noindent\textbf{Two-Stage Architecture.} At each request: (1) retrieval returns
top-$M$ candidates; (2) a feature vector is assembled per candidate from a
distributed key-value feature store; (3) the LTR model scores and reranks; (4)
top-$K$ sets are returned. The feature store decouples engagement signals from
the retrieval index, enabling independent refresh cadences and rapid feature
iteration. The LTR service runs as a separate layer, enforcing a sub-350 ms
timeout with graceful fallback to Stage-1 ordering. The blended page displays $K = 6$ sets---intentionally
small, as studying a flashcard set requires sustained attention, unlike scanning a
news headline, so users will not evaluate a long result list. Rerank@$K$ reranks
the displayed $K$ candidates; Rerank@$2K$ reranks $2K$ and displays top
$K$---depth is a tunable quality lever whose optimal value lies on
the quality--latency frontier.

\noindent\textbf{Production Scale and Cost.} The LTR service runs on Kubernetes
with horizontal pod autoscaling within a pre-defined range of small multi-CPU
pods. Over the 26-day experiment window: p99 latency 200--250 ms, error rate
$<0.02\%$; these errors fell back automatically to the Stage-1 ordering, yielding
zero production incidents. Small pods cold-start in seconds, enabling elastic
response to school-hours traffic spikes---matching the platform's usage pattern.
Cost efficiency is a first-class constraint: our XGBoost model fits a small pod,
whereas a 100+ GB embedding-serving model would require a larger pod. By our
internal infrastructure estimate this corresponds to roughly a $4\times$
serving-cost increase that would compound under horizontal scale; as we did not
deploy such a model, this figure is an internal projection rather than a measured
comparison.

\section{Training Data, Features, and Model}
\noindent\textbf{Supervision.} We use \emph{study} as the label: a set is
positive ($y = 1$) if the user accumulates $\ge 30$ seconds of non-idle
engagement. Study requires sustained commitment and provides a closer behavioral
proxy for learning utility than clicks; users often preview multiple sets briefly
before committing
to one, so a click alone indicates inspection rather than utility. Training uses
search sessions as the unit with strict temporal splits: all features at time $t$
use data strictly before $t$, preventing leakage from evolving engagement
aggregates.

\noindent\textbf{Features.} The production model uses 121 features in four
groups: (1) Retrieval Score (semantic similarity, heuristic boosts); (2) Query
Features (request-time signals); (3) Set Features (metadata, content statistics,
multi-window engagement aggregates); (4) User Features (subject affinity,
behavioral history, context). We use tabular features rather than
high-dimensional embeddings for three production reasons: (i)~\emph{Cold-start
robustness}: ID-based embedding tables degrade for new users with sparse history;
our model instead initializes user behavioral features to zero while retaining
request-context attributes (e.g., timezone, platform), learning to degrade
gracefully without a separate fallback model. (ii)~\emph{Serving cost}: combined
embeddings easily exceed 1,000+ dimensions, making feature-store storage,
retrieval, and serving substantially more expensive in memory and latency.
(iii)~\emph{No retrieval redundancy}: the retrieval stage already performs
embedding-based semantic matching; a neural reranker risks relearning the same
signal rather than the complementary behavioral differentiation that breaks ties
under saturation.

\noindent\textbf{Model.} We use LambdaMART \cite{wu2010} in XGBoost
\cite{chen2016} with the \texttt{rank:ndcg} objective, which scales the pairwise
logistic loss by the absolute change in normalized discounted cumulative gain
(NDCG), so studied sets rank above
non-studied sets and toward the top within the same impression. Model selection
uses NDCG@1 on temporal held-out data, reflecting the priority of placing the
best-for-this-user item at rank 1. The reported snapshot (Table~\ref{tab:offline})
uses $\approx$285 trees at learning rate 0.1, with greater tree depth and stronger
L1/L2 regularization than XGBoost defaults, trained on tens of millions of search
impressions. Stage-1 retrieval is a billion-parameter pretrained text bi-encoder
producing 768-dimensional embeddings, with candidates retrieved via approximate
nearest-neighbor (ANN) search.

\section{Offline Evaluation}
Table~\ref{tab:offline} (finalized 121-feature model, a February 2026 held-out
day) shows the reranker improves NDCG@1 by +2.56\% over the Stage-1 retrieval
baseline on that split. Lift decreases monotonically from rank 1 to rank 6: per
impression, users tend to commit to studying at most one set (studying requires
sustained investment), even though they may briefly preview multiple sets before
deciding. Labels are therefore binary (one positive at most). For binary labels with at
most one positive, NDCG@1 is essentially hit-rate@1, so the shrinking lift from
@1 to @6 is expected from the metric, not a separate result.

\begin{table}[t]
\caption{Offline Ranking Quality. Lift = relative gain over Stage-1 baseline.}
\label{tab:offline}
\centering
\begin{tabular}{lcccc}
\hline
Model & NDCG@1 & NDCG@2 & NDCG@4 & NDCG@6 \\
\hline
Reranker & .4734 & .5963 & .6849 & .7197 \\
Baseline & .4616 & .5846 & .6745 & .7125 \\
Lift & +2.56\% & +2.00\% & +1.54\% & +1.00\% \\
\hline
\end{tabular}
\end{table}

Feature-group ablations---an earlier model snapshot on a different, November 2025
held-out day---confirm that user signals are load-bearing: LTR without user
features scores 0.3719 NDCG@1, a $-22.6\%$ regression against the Stage-1
retrieval baseline (0.4804 on that split), consistent with the non-user features
providing insufficient differentiation: with little signal beyond the strong
semantic prior, the reranker perturbs an already-good ordering rather than
improving it. Adding user
context and behavioral features recovers to 0.5041 (+4.9\%). Under relevance
saturation, remaining headroom lies primarily in user-conditioned
differentiation. All ablation conditions share identical architecture,
hyperparameters, and temporal train/val/test splits; only the available feature
groups differ. Metrics are reported on the held-out test set, ensuring reported
gains reflect generalization rather than in-sample fit.

\section{Online Experiments}
\noindent\textbf{Design.} Experiments run on web search traffic (Feb 6--Mar 3,
2026; $\approx$5.8M sessions). Randomization is at the visitor level
($\approx$490K--597K per arm); significance is assessed using a frequentist
framework with the delta method t-test, which correctly handles the visitor-level
randomization / session-level metric mismatch. The primary metric is
Search-to-Study (all content types) per search session. The platform's blended
page surfaces multiple content types (flashcard sets, practice tests, study
guides, textbooks). Aggregating across all types guards against cannibalization:
a flashcard-set-only metric could register a spurious gain if the reranker merely
redistributes attention rather than increasing net study engagement.
Per-content-type slices are tracked as diagnostic metrics. Three variants share
the same retrieval stack: Control (no reranking), Rerank@$K$, Rerank@$2K$.

\noindent\textbf{Results.} Table~\ref{tab:online} reports outcomes. Rerank@$2K$
produces statistically significant changes across all reported metrics, including
significant gains in the primary and downstream engagement metrics, with
the primary lift at +2.70\% (95\% confidence interval: [+1.56\%, +3.84\%]). Rerank@$K$ yields
consistently smaller, non-significant effects. Fewer searches per user ($-1.41\%^{*}$) could indicate greater search
efficiency or simply lower user engagement; the concurrent rise in study time
(+0.91\% at 7 days) and engaged learner rate (+0.56\% at 7 days) favors
efficiency, consistent with users finding useful content faster. The
persistence of these downstream engagement metrics across the seven-day
measurement window indicates sustained study engagement, not transient novelty
effects.

\begin{table}[t]
\caption{Online Experiment Results. R@K = Rerank@$K$; R@2K = Rerank@$2K$.
$^{***}$ $p<0.001$, $^{**}$ $p<0.01$, $^{*}$ $p<0.05$; n.s.
$\dagger$ Engaged learner = answered $\ge 5$ questions in a session.
$\ddagger$ Baseline values not disclosed.}
\label{tab:online}
\centering
\begin{tabular}{lccc}
\hline
Metric & Ctrl & R@K & R@2K \\
\hline
Search-to-Study (all types) & 27.3\% & +1.12\% n.s. & +2.70\%$^{***}$ \\
Search-to-Click & 46.5\% & +0.31\% n.s. & +1.38\%$^{***}$ \\
\% Users w/ Study & 46.9\% & +0.30\% n.s. & +0.96\%$^{***}$ \\
1--7D Retention & 10.2\% & +0.21\% n.s. & +1.22\%$^{*}$ \\
Avg searches/user & 3.981 & $-0.51\%$ n.s. & $-1.41\%^{*}$ \\
Study time 1D & ---$^{\ddagger}$ & n.s. & +0.97\%$^{*}$ \\
Study time 7D & ---$^{\ddagger}$ & n.s. & +0.91\%$^{*}$ \\
Eng.\ learner 1D$^{\dagger}$ & ---$^{\ddagger}$ & n.s. & +0.73\%$^{**}$ \\
Eng.\ learner 7D$^{\dagger}$ & ---$^{\ddagger}$ & n.s. & +0.56\%$^{**}$ \\
\hline
\end{tabular}
\end{table}

\noindent\textbf{Segmentation.} Personalization is strongest for logged-in users
(Free: $+2.81\%^{***}$, Paid: $+2.51\%^{*}$), consistent with behavioral history
contributing to the lift; gains are non-significant for logged-out users (+1.30\%), where the
reranker operates on request-context only. By query length, gains peak for
1-token queries ($+3.74\%^{***}$), where user intent is most ambiguous and
near-ties most numerous, then decrease as queries become more specific
---consistent with the saturation hypothesis.

\section{Analysis}
\begin{figure*}[t]
\centering
\includegraphics[width=0.65\textwidth]{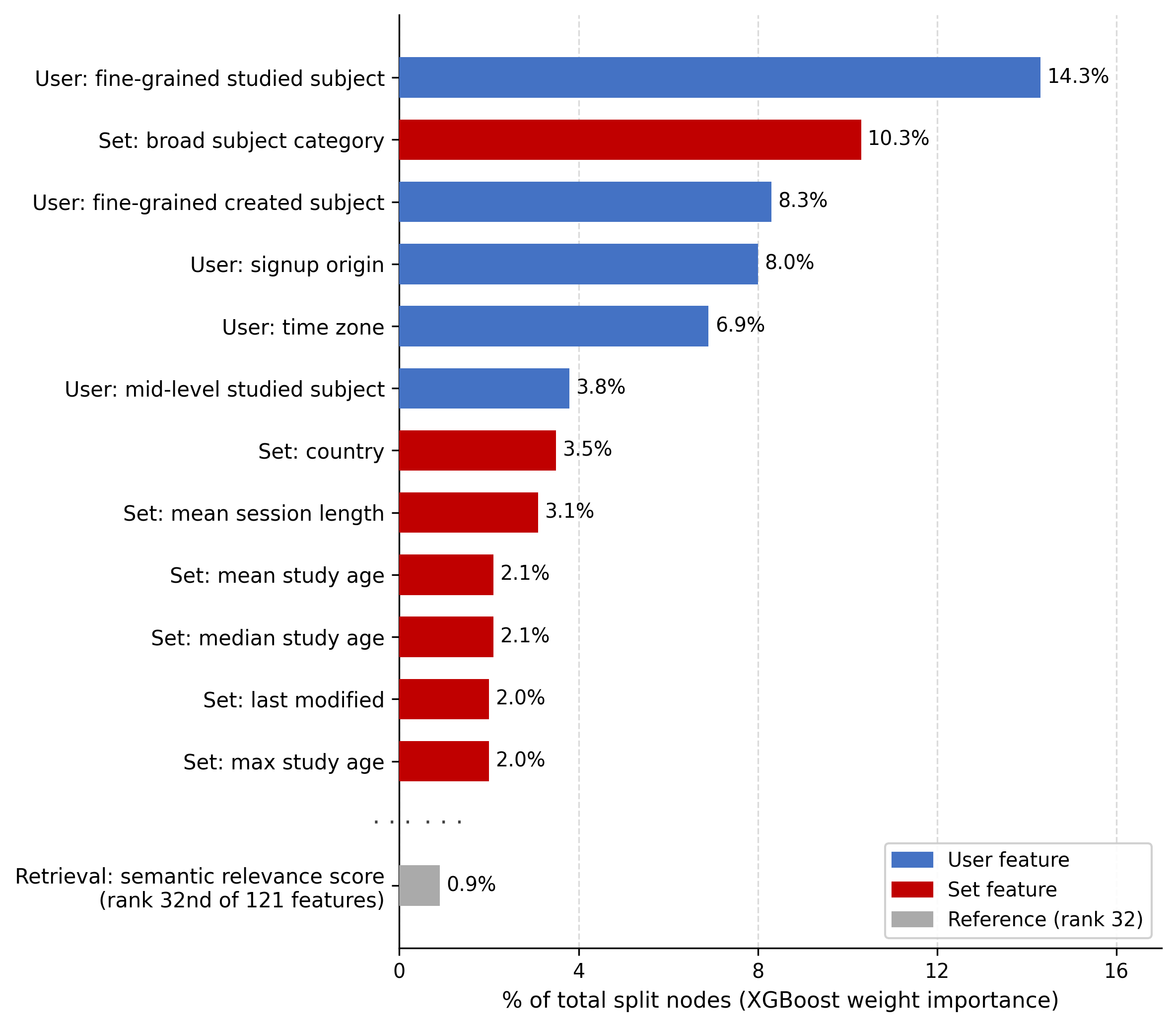}
\caption{Top-12 features by XGBoost split-count importance (user=blue, set=red).
Semantic score: rank 32nd (0.86\%). Subject-affinity dominates.}
\label{fig:feat}
\end{figure*}
\noindent\textbf{Feature Importance.} Fig.~\ref{fig:feat} shows XGBoost
split-count importance across 121 features (471,523 total splits). User features
account for 40.6\% of all splits despite comprising only 30 of 121 features. The
top feature---a user subject-affinity signal---accounts for 14.3\% of splits; the
top three are all subject-affinity signals. The semantic retrieval score ranks
32nd (0.86\%): the reranker learns largely complementary signal, not retrieval
redundancy. This supports the two-stage design and indicates that under relevance
saturation, behavioral differentiation---not better semantic matching---is the
remaining quality lever. However, the specific feature ordering from split-count
importance is only indicative, not a causal or definitive ranking.

\noindent\textbf{Reranking Depth.} Rerank@$K$ yields no statistically significant effects;
Rerank@$2K$ yields statistically significant effects across all reported metrics---showing that greater
ranking depth beyond the display cutoff was the differentiator in this experiment. Top-$K$ retrieved items are not strictly better than
those just below the display cutoff: $2K$ exposes more near-tied candidates to
user-aware differentiation. Depth is a tunable parameter worth optimizing;
identifying a latency-bounded optimal depth beyond $K$ and $2K$ remains future
work. At $M = 2K$, observed p99 is in the 200--250 ms range, well within our
production latency budget.

\section{Lessons and Conclusion}
We presented a production two-stage search ranking system validated by a
large-scale randomized online experiment (+2.70\% Search-to-Study; study time
+0.91\% at 7 days; engaged learner rate +0.56\% at 7 days). We highlight four
practical lessons from this deployment:
\begin{enumerate}
\item \emph{Diagnose saturation before building a reranker.} Tight top-$K$ score
spread signals that behavioral signals---not better retrieval---are the remaining
quality lever.
\item \emph{User features are load-bearing, not optional.} LTR without behavioral
signals underperforms retrieval; personalization earns the reranker its place in
the stack.
\item \emph{Reranking depth is an underexploited quality lever.} Ranking deeper
than the user-interface display cutoff produced significant impact under relevance saturation;
identifying the optimal, latency-bounded ranking depth is worth investigating.
\item \emph{Lightweight tabular rerankers can be an operationally attractive
starting point.} In our deployment, small XGBoost pods cold-started in seconds,
letting the service autoscale elastically to intraday and seasonal traffic swings
while holding p99 latency in the 200--250 ms range; the model was also rapidly
iterable and robust under cold-start. By our internal infrastructure estimate, a
comparable embedding-serving setup would cost roughly $4\times$ as much to serve.
For teams facing bursty, seasonal traffic under tight serving-cost and iteration
constraints, a lightweight tabular reranker is worth evaluating before committing
to higher-footprint alternatives. We did not benchmark alternative architectures,
so we report this as an operational observation rather than a comparative result.
\end{enumerate}
We hypothesize that the saturation diagnostic and behavioral-signal-first
principle may transfer to other homogeneous user-generated content domains where
semantic retrieval saturates and user context becomes the dominant ranking lever;
validation beyond our single-platform study remains future work.

\IEEEtriggeratref{6}


\begin{thebibliography}{10}
\bibitem{liu2009} T.-Y. Liu, ``Learning to rank for information retrieval,''
\emph{Found. Trends Inf. Retr.}, vol. 3, no. 3, pp. 225--331, 2009.
doi:10.1561/1500000016
\bibitem{wu2010} Q. Wu, C. J. C. Burges, K. M. Svore, and J. Gao, ``Adapting
boosting for information retrieval measures,'' \emph{Inf. Retr.}, vol. 13,
pp. 254--270, 2010. doi:10.1007/s10791-009-9112-1
\bibitem{xiong2021} L. Xiong et al., ``Approximate nearest neighbor negative
contrastive learning for dense text retrieval,'' in \emph{Proc. ICLR}, 2021.
\bibitem{khattab2020} O. Khattab and M. Zaharia, ``ColBERT: Efficient and
effective passage search via contextualized late interaction over BERT,'' in
\emph{Proc. SIGIR}, 2020, pp. 39--48. doi:10.1145/3397271.3401075
\bibitem{teevan2005} J. Teevan, S. T. Dumais, and E. Horvitz, ``Personalizing
search via automated analysis of interests and activities,'' in \emph{Proc.
SIGIR}, 2005, pp. 449--456. doi:10.1145/1076034.1076111
\bibitem{zeng2023} H. Zeng, S. Kallumadi, Z. Alibadi, R. Nogueira, and H. Zamani,
``A personalized dense retrieval framework for unified information access,'' in
\emph{Proc. SIGIR}, 2023, pp. 121--130. doi:10.1145/3539618.3591626
\bibitem{yu2021} L. Yu et al., ``Real-time personalized ranking in e-commerce
search,'' in \emph{SIGIR eCom Workshop}, 2021.
\bibitem{kohavi2009} R. Kohavi, R. Longbotham, D. Sommerfield, and R. M. Henne,
``Controlled experiments on the web: survey and practical guide,'' \emph{Data
Min. Knowl. Discov.}, vol. 18, no. 1, pp. 140--181, 2009.
doi:10.1007/s10618-008-0114-1
\bibitem{joachims2017} T. Joachims, A. Swaminathan, and T. Schnabel, ``Unbiased
learning-to-rank with biased feedback,'' in \emph{Proc. WSDM}, 2017,
pp. 781--789. doi:10.1145/3018661.3018699
\bibitem{chen2016} T. Chen and C. Guestrin, ``XGBoost: A scalable tree boosting
system,'' in \emph{Proc. KDD}, ACM, 2016, pp. 785--794.
doi:10.1145/2939672.2939785
\end{thebibliography}
\end{document}